\documentclass[11pt]{article}

\usepackage{amsmath,amssymb,amsthm}
\usepackage{tensor}
\usepackage[normalem]{ulem}
\usepackage[dvipsnames]{xcolor}%
\usepackage[numbers,sort&compress]{natbib}
\usepackage{xurl}

\usepackage{hyperref}

\hypersetup{
  colorlinks=true,
  linkcolor=blue,
  citecolor=blue,
  urlcolor=blue
}

\providecommand{\doi}[1]{\href{https://doi.org/#1}{\nolinkurl{doi:#1}}}

\DeclareMathSymbol{\gg}{\mathrel}{symbols}{"1D}
\newcommand{\Sext}{\hyp_{\mathrm{ext}}}
\newcommand{\Mext}{\mcM_{\mathrm{ext}}}
\newcommand{\doc}{\ll\Mext\gg}

\newcommand{\hyp}{{\mycal S}}

\RequirePackage{mathrsfs}
\newcommand{\mycal}{\mathscr}
\newcommand{\hsection}{\mathcal{S}}

\providecolor{lcolor}{HTML}{6A1B9A}
\providecolor{cccolor}{HTML}{00796B}
\providecolor{scolor}{HTML}{827717}
\providecolor{impx}{HTML}{8D6E63}
\providecolor{hollywoodcerise}{HTML}{F400A1}
\providecolor{ferngreen}{HTML}{4F7942}
\providecolor{deeplilac}{HTML}{9955BB}
\providecolor{antiquefuchsia}{HTML}{915C83}
\providecolor{junglegreen}{HTML}{29AB87}
\providecolor{Junglegreen}{HTML}{29AB87}
\providecolor{ballblue}{HTML}{21ABCD}
\providecolor{bluegray}{HTML}{6699CC}
\providecolor{airforceblue}{HTML}{5D8AA8}
\providecolor{darkcerulean}{HTML}{08457E}

\newcounter{mnotecount}[section]
\renewcommand{\themnotecount}{\thesection.\arabic{mnotecount}}

\newcommand{\mnote}[1]
{\protect{\stepcounter{mnotecount}}$^{\mbox{\footnotesize
				$
				\bullet$\themnotecount}}$ \marginpar{
			\raggedright\tiny\em
			$\!\!\!\!\!\!\,\bullet$\themnotecount: #1} }

\newcommand{\bel}[1]{\begin{equation}\label{#1}}
\newcommand{\ee}{\end{equation}}
\newcommand{\bea}{\begin{eqnarray}}
\newcommand{\bean}{\begin{eqnarray}\nonumber}
\newcommand{\beal}[1]{\begin{eqnarray}\label{#1}}
\newcommand{\eea}{\end{eqnarray}}
\newcommand{\eeal}[1]{\label{#1}\end{eqnarray}}
\newcommand{\bed}{\begin{deqarr}}
\newcommand{\eed}{\end{deqarr}}
\newcommand{\bedl}[1]{\begin{deqarr}\label{#1}}
\newcommand{\eedl}[2]{\arrlabel{#1}\label{#2}\end{deqarr}}

\newcommand{\Lie}{\mathcal{L}}

\newcommand{\mcM}{{\mycal M}}

\newtheoremstyle{normal} 
  {5pt} 
  {5pt} 
  {\rm} 
  {} 
  {\sc} 
  {} 
  {0.5em} 
  {} 

\newtheoremstyle{italics} 
  {5pt} 
  {5pt} 
  {\it} 
  {} 
  {\sc} 
  {} 
  {0.5em} 
  {} 

\newtheoremstyle{indentnormal} 
  {5pt} 
  {5pt} 
  {\addtolength{\leftskip}{1.5 em}\rm} 
  {} 
  {\sc} 
  {} 
  {0.5em} 
  {} 

\newtheoremstyle{indentitalics} 
  {5pt} 
  {5pt} 
  {\addtolength{\leftskip}{1.5 em}\it} 
  {} 
  {\sc} 
  {} 
  {0.5em} 
  {} 

\newtheoremstyle{indentnormalsmall} 
  {5pt} 
  {5pt} 
  {\addtolength{\leftskip}{1.5 em}\rm\small} 
  {} 
  {\sc} 
  {} 
  {0.5em} 
  {} 

\newtheoremstyle{indentnormalsmallvoid} 
  {5pt} 
  {5pt} 
  {\addtolength{\leftskip}{1.5 em}\rm\small} 
  {} 
  {\sc} 
  {} 
  {0em} 
  {} 

\makeatletter
\def\renewtheorem#1{%
  \expandafter\let\csname#1\endcsname\relax
  \expandafter\let\csname c@#1\endcsname\relax
  \gdef\renewtheorem@envname{#1}
  \renewtheorem@secpar
}
\def\renewtheorem@secpar{\@ifnextchar[{\renewtheorem@numberedlike}{\renewtheorem@nonumberedlike}}
\def\renewtheorem@numberedlike[#1]#2{\newtheorem{\renewtheorem@envname}[#1]{#2}}
\def\renewtheorem@nonumberedlike#1{
\def\renewtheorem@caption{#1}
\edef\renewtheorem@nowithin{\noexpand\newtheorem{\renewtheorem@envname}{\renewtheorem@caption}}
\renewtheorem@thirdpar
}
\def\renewtheorem@thirdpar{\@ifnextchar[{\renewtheorem@within}{\renewtheorem@nowithin}}
\def\renewtheorem@within[#1]{\renewtheorem@nowithin[#1]}
\makeatother

\newtheorem{Theorem} {\sc {Theorem}\rm}[section]

\newtheorem{Definition}[Theorem]{\sc  Definition\rm}

\newtheorem{Proposition} [Theorem] {\sc  Proposition\rm}

\theoremstyle{normal}

\newtheorem{remark}[Theorem]{\sc Remark\rm}

\theoremstyle{indentnormalsmall}

\theoremstyle{indentnormalsmallvoid}

\numberwithin{equation}{section}
\numberwithin{figure}{section}
\numberwithin{table}{section}

\title{Degenerates are Killing}

\author{Piotr T. Chru\'sciel%
\thanks{Beijing Institute for Mathematical Sciences and Applications, Huairou, China, and Center for Theoretical Physics, Polish Academy of Sciences, Warsaw, Poland.}
\thanks{Email 
\href{mailto:pchrusciel@cft.edu.pl}{pchrusciel@cft.edu.pl}, URL \href{https://homepage.univie.ac.at/piotr.chrusciel/}{homepage.univie.ac.at/piotr.chrusciel/}.}
} 

\date{\today}

\begin{document}

\maketitle

\begin{abstract}   
We show that rotating degenerate horizons in stationary, analytic, vacuum, suitably regular spacetimes are Killing horizons, removing thus a Diophantine condition in a previous theorem of Hollands and Ishibashi. An infinite-jets version of the theorem is established if the hypothesis of analyticity is dropped. 
\end{abstract}

\begin{center}
{%
\begin{minipage}{0.91\textwidth}
\small
\textbf{AI disclaimer.} AI contributed the key idea, and helped write the manuscript. 
\end{minipage}}
\end{center}
\medskip

\tableofcontents

\section{Introduction}
\label{s6XII26.HI.introduction}

Hollands and Ishibashi proved the rigidity theorem for degenerate stationary black holes in higher dimensions, assuming a Diophantine condition on the angular velocities of the horizon~\cite[Theorems~1 and~2]{HollandsIshibashiExtremal}.
The non-degenerate case had been settled by Hollands, Ishibashi and Wald~\cite{HollandsIshibashiWald2007}.
We show that the Diophantine condition is not needed in vacuum.
One is  thus led to the following result, which is obtained from Theorem~\ref{6XII26.HI.smooth.theorem} below and from \cite{HollandsIshibashiWald2007} by   arguments which are standard by now, and which will be omitted.

\begin{Theorem}
\label{6XII26.HI.theorem}
Let $(\mcM ,g)$ be an analytic, asymptotically flat,
 $d$-dimensional 
solution of the vacuum Einstein equations,
 $d\geq4$.
Let $t$ be a Killing field which is timelike at large distances such  that $(\mcM ,g,t)$ is $I^+$-regular in the sense of Definition~\ref{6XII26.HI.Iplus.definition}, with a connected future event horizon $\mathcal E^+\ne \emptyset$.
\begin{enumerate}
\item
There exists a Killing field $K$, whose orbits are tangent to the null generators of $\mathcal E^+$, defined in a region which covers $\mathcal E^+$ and the domain of outer communications $\doc $. 
\item
If $t$ is not tangent to the generators of $\mathcal E^+$, then there exist $N\geq1$ mutually commuting Killing fields $\psi_1,\ldots,\psi_N$, with closed orbits of period $2\pi$, defined in a region which covers $\mathcal E^+$ and the domain of outer communications.
They commute with $t$, and there are constants $\Omega_i$ such that
\begin{equation}
 t=K+\sum_{i=1}^{N}\Omega_i\psi_i
    \,.
 \label{6XII26.HI.decomposition}
\end{equation}
\end{enumerate}
\end{Theorem}

\begin{remark}
We have assumed that $\hsection $ is connected for simplicity of notation. If $\hsection$ has several components, one  obtains a decomposition as in \eqref{6XII26.HI.decomposition} for each component, with component-dependent vectors $K$ and $\psi_i$.
\qed
\end{remark}

The non-degenerate case is essentially  \cite{HollandsIshibashiWald2007}. The new claim above is the degenerate case without the Diophantine condition assumed in~\cite[Theorems~1 and~2]{HollandsIshibashiExtremal}.
In the vacuum case that condition enters their proofs only through~\cite[Lemma~1]{HollandsIshibashiExtremal}.
The lemma is used once, to solve~\cite[equation~(22)]{HollandsIshibashiExtremal}.
We solve this equation by a different argument in Proposition~\ref{6XII26.HI.prop} below.
Matter fields, treated in~\cite[Section~3]{HollandsIshibashiExtremal}, are not considered here. 
 
{
Without assuming analyticity we have the following local result, where an arbitrary cosmological constant $\Lambda$ is allowed.

\begin{Theorem}
\label{6XII26.HI.smooth.theorem}
Let $(\mcM ,g)$, $t$ and $\mathcal H$ satisfy the assumptions of Section~\ref{s6XII26.HI.setting}, with $\Lambda\in\mathbb R$.
There are a connected neighbourhood $\mathcal U$ of $\mathcal H$ and a smooth vector field $K$ on $\mathcal U$, normal to $\mathcal H$ and commuting with $t$, such that
\begin{equation}
 \left.(\Lie_\ell)^m(\Lie_Kg)\right|_{\mathcal H}=0
    \,,
 \qquad
 m=0,1,2,\ldots
    \,,
 \label{6XII26.HI.formal.Killing}
\end{equation}
for every smooth vector field $\ell$ transverse to $\mathcal H$.
If $t$ is not tangent to the generators of $\mathcal H$, there are $N\geq1$ mutually commuting smooth vector fields $\psi_1,\ldots,\psi_N$ on $\mathcal U$, with $2\pi$-periodic flows, and constants $\Omega_i$, such that~\eqref{6XII26.HI.decomposition} holds on $\mathcal U$.
The fields $\psi_i$ commute with $t$ and $K$.
They satisfy~\eqref{6XII26.HI.formal.Killing} with $K$ replaced by $\psi_i$.
If $g$, $\mathcal H$ and $\hsection$ are analytic, then $K$ and the $\psi_i$ are Killing vector fields on $\mathcal U$.
\end{Theorem}

The fields $K$ and $\psi_i$ are defined on all of $\mathcal U$ by explicit formulae in Gaussian null coordinates.
No analytic continuation is used, so $\mathcal U$ need not be simply connected.
For asymptotically anti-de Sitter black holes with $\Lambda<0$, compare~\cite[Section~4]{HollandsIshibashiWald2007}.
}%

The idea of the proof is as follows.
Two equations of the form
\begin{equation}
 \Lie_s(\,\cdot\,)=\mbox{source}
 \label{6XII26.HI.form}
\end{equation}
arise on a section of the horizon, namely equations~(19) and~(22) of~\cite{HollandsIshibashiExtremal}.%
\footnote{{All references to~\cite{HollandsIshibashiExtremal} are to arXiv:0809.2659v1. The equation numbering differs for some equations in the published version.}}
Here $s$ is the part of $t$ tangent to the section.
Hollands and Ishibashi solve~(19) for all angular velocities, by an elliptic argument based on the Einstein equation~\cite[equation~(14)]{HollandsIshibashiExtremal}.
In the paragraph before their equation (27), they remark that no relation analogous to (14) seems to be available for their equation (22), which reads 
\[
\mathcal L_s\widetilde u=1-e^{-F}
    \,.
\]
We provide one:
\begin{equation}
 \mathcal P(1-e^{-F})=-\Lie_s\Psi
    \,.
 \label{6XII26.HI.intro.identity}
\end{equation}
Here   $\mathcal P$ is an elliptic operator which commutes with $\Lie_s$, and $\Psi$ is built from the first transverse derivative of the metric at the horizon; see  \eqref{6XII26.HI.defs} below.
The identity follows from the vacuum Einstein equations.
One then solves using $\mathcal P$ instead of $\Lie_s$, and no small divisors appear.

For related results see~\cite{Hawking1972,HawkingEllis1973,MoncriefIsenberg1983,MoncriefIsenberg2008,AlexakisIonescuKlainerman2010,MoncriefIsenberg2020,PetersenRacz2023,Petersen2021Extension,Petersen2021Wave,KronckePetersen2024} on rigidity, \cite{Reall2003,KunduriLuciettiReall2007,DunajskiLucietti2026,CollingDunajskiKunduriLucietti2026} on near-horizon geometries, and~\cite{HounnonkpeMinguzzi2025,HounnonkpeMinguzzi2026,HounnonkpeMinguzzi2025Flows} on the regularity, surface gravity and classification of horizons.
{Smooth uniqueness near degenerate Killing horizons with $\Lambda>0$ is studied in~\cite{Zhou2026}.}
 
In dimension $d=4$, the global uniqueness problem without analyticity is addressed in~\cite{HuangLiLiZhu2026}  for non-degenerate connected horizons.
No equivalent result is known in higher dimensions.
For degenerate horizons no equivalent is known yet, in any dimension.

\section{Setting}
\label{s6XII26.HI.setting}

We use the 
notation and conventions of~\cite[Section~2]{HollandsIshibashiExtremal}, with one change: the section of the horizon is denoted by $\hsection$ instead of $\Sigma$.
Our arguments are local near the horizon.
We assume that the spacetime $(\mcM ,g)$ is smooth, of dimension $d\geq4$, and
\begin{equation}
 R_{\mu\nu}=\frac{2\Lambda}{d-2}\,g_{\mu\nu}
    \,,
 \label{6XII26.HI.Einstein}
\end{equation}
for some $\Lambda\in\mathbb R$.
The vector field $t$ is Killing, and $\mathcal H$ is a smooth null hypersurface, invariant under the flow of $t$, such that:
\begin{enumerate}
\item[(a)]
the orbits of $t$ on $\mathcal H$ are complete, 
and a compact, connected, spacelike submanifold $\hsection\subset\mathcal H$ meets each of them exactly once, transversally;
\item[(b)]
the null second fundamental form of $\mathcal H$ vanishes;
\item[(c)]
the horizon is degenerate, in the sense of \eqref{6XII26.HI.kappa}.
\end{enumerate}
We choose the time orientation near $\mathcal H$ so that the vector field $n$ in~\eqref{6XII26.HI.t} is future directed.  
Condition~(b) is an assumption in this local setting.
For the event horizon of Theorem~\ref{6XII26.HI.theorem}, both~(a) and~(b) follow directly or indirectly from the global hypotheses.
 
Let $\hsection(u)$ be the image of $\hsection$ under the flow of $t$ at time $u$.
On $\mathcal H$ we have
\begin{equation}
 t=n+s
    \,,
 \label{6XII26.HI.t}
\end{equation}
where $n$ is null and future directed, with $\Lie_nu=1$, and $s$ is tangent to $\hsection(u)$.
Near $\mathcal H$ we use the Isenberg--Moncrief coordinates $(u,r,x^a)$, also known as Gaussian null coordinates, with 
$$
 \mbox{$\mathcal H=\{r=0\}$ and $n=\partial_u$,}
$$
in which
\begin{equation}
 g=2\bigl(dr-r\alpha\,du-r\beta_a\,dx^a\bigr)du
   +\gamma_{ab}\,dx^a dx^b
    \,.
 \label{6XII26.HI.gnc}
\end{equation}
We write $\hsection(u,r)$ for the surfaces of constant $u$ and $r$, so that $\hsection(u,0)=\hsection(u)$, and   $D$ and $\mathcal R_{ab}$ for the Levi-Civita connection and the Ricci tensor of $\gamma_{ab}$ on $\hsection(u,r)$.
 
The vector field 
$$
 \ell:=\partial_r
$$
is null and past directed.
The fields $\alpha$, $\beta_a$, $\gamma_{ab}$, $n$ and $\ell$ are invariant under the flow of $t$. 

On $\mathcal H$ one has~\cite[equations~(13)--(14)]{HollandsIshibashiExtremal}
\begin{equation}
 \Lie_n\gamma_{ab}=0
    \,,
 \qquad
 \Lie_s\gamma_{ab}=0
    \,,
 \qquad
 D_a\alpha=-\frac12\Lie_s\beta_a
    \,.
 \label{6XII26.HI.horizon}
\end{equation}
{The first equation is assumption~(b). 
The second one says that $s$ is a Killing vector field of $(\hsection,\gamma)$.
The cosmological constant does not enter the last one, because $g(n,X)=0$ on $\mathcal H$ for $X$ tangent to $\mathcal H$.}
The horizon is called \emph{degenerate} if~\cite[equation~(15)]{HollandsIshibashiExtremal}
\begin{equation}
 \kappa
 :=
 \frac{1}{\operatorname{Vol}_\gamma(\hsection)}
 \int_\hsection\alpha\,dV_\gamma
 =0
    \,.
 \label{6XII26.HI.kappa}
\end{equation}
We assume this from now on.
There is then a smooth function $F$ on $\hsection$ such that~\cite[equation~(19)]{HollandsIshibashiExtremal}
\begin{equation}
 \Lie_sF=\alpha
    \,.
 \label{6XII26.HI.F}
\end{equation}
We set
\begin{equation}
 \rho:=e^{-F}
    \,.
 \label{6XII26.HI.rho}
\end{equation}

The closure $\mathbb T$ of the flow of $s$ in the isometry group of $(\hsection,\gamma)$ is a torus~\cite[before equation~(27)]{HollandsIshibashiExtremal}.
Let $d\Phi$ be the normalised Haar measure on $\mathbb T$.
For a covariant tensor field $U$ on $\hsection$ we set
\begin{equation}
 \mathcal AU:=\int_{\mathbb T}\Phi^*U\,d \Phi 
    \,.
 \label{6XII26.HI.average}
\end{equation}
{The operator $\mathcal A$ commutes with $D$, because each $\Phi\in\mathbb T$ is an isometry of $(\hsection,\gamma)$: indeed, each $\Phi\in\mathbb T$ is an isometry of $(\hsection,\gamma)$, so that $\Phi^*(DU)=D(\Phi^*U)$, and}
\begin{equation}
 D(\mathcal AU)
 =\int_{\mathbb T}D(\Phi^*U)\,d\Phi
 =\int_{\mathbb T}\Phi^*(DU)\,d\Phi
 =\mathcal A(DU)
    \,.
 \label{6XII26.HI.average.D}
\end{equation}
Further, $\mathcal A(\Lie_sU)=0$.
Indeed, let $\Phi_\tau\in\mathbb T$ be the flow of $s$.
The Haar measure is invariant under the translation $\Phi\mapsto\Phi_\tau\circ\Phi$ of $\mathbb T$.
Hence
\begin{equation}
 \mathcal A(\Phi_\tau^*U)
 =\int_{\mathbb T}(\Phi_\tau\circ\Phi)^*U\,d\Phi
 =\mathcal AU
    \,.
 \label{6XII26.HI.average.invariance}
\end{equation}
 Differentiating with respect to $\tau$ at $\tau=0$ gives the claim. 

The function $\mathcal A\rho$ is positive and invariant under $\mathbb T$.
Replacing $F$ by $F+\log(A\rho)$, and hence $\rho$ by $\rho/(A\rho)$, preserves~\eqref{6XII26.HI.F}.
Keeping the same notation for the new functions, we obtain
\begin{equation}
 \mathcal A\rho=1
    \,.
 \label{6XII26.HI.normalisation}
\end{equation}
This is the normalisation of~\cite[equation~(26)]{HollandsIshibashiExtremal}, since time averages along the flow of $s$ coincide with averages over $\mathbb T$ \cite[Section~51]{Arnold1989}.

The Killing field $K$ of Theorem~\ref{6XII26.HI.theorem} is constructed in~\cite{HollandsIshibashiExtremal} as an extension of $e^Fn$.
The construction requires a new section of $\mathcal H$.
This section exists if and only if there is a smooth function $h$ on $\hsection$ such that~\cite[equations~(16)--(22)]{HollandsIshibashiExtremal}
\begin{equation}
 \Lie_sh=1-\rho
    \,.
 \label{6XII26.HI.h}
\end{equation}

Fields on $\mathcal H$ which are invariant under the flow of $t$ are identified with fields on $\hsection$.

We finish this section by recalling the definition of \emph{$I^+$-regularity}. 
For this let $\phi_\tau$ be the flow of $t$, and let $\Sext $ be an asymptotically flat end.
Set
\begin{equation}
 \mcM _{\mathrm{ext}}:=\bigcup_{\tau\in\mathbb R}\phi_\tau(\Sext )
    \,,
 \label{6XII26.HI.Mext}
\end{equation}
with the domain of outer communications, denoted by $\doc$, and the future event horizon, denoted by $\mathcal E^+$, defined as
\begin{equation}
 \doc 
 :=I^+(\mcM _{\mathrm{ext}})\cap I^-(\mcM _{\mathrm{ext}})
    \,,
 \quad
 \mathcal E^+:=\partial(\doc) \cap I^+(\mcM _{\mathrm{ext}})
    \,.
 \label{6XII26.HI.DOC}
\end{equation}

\begin{Definition}[$I^+$-regularity]
\label{6XII26.HI.Iplus.definition}
Following~\cite[Definition~1.1]{ChruscielCosta2008}, $(\mcM ,g,t)$ is $I^+$-regular if $t$ is complete, $\doc $ is globally hyperbolic, and $\doc $ contains a connected acausal spacelike hypersurface $\hyp\supset \Sext $ 
whose closure is a topological manifold with boundary, consisting
of a compact set and finitely many asymptotic ends, and whose
boundary is a topological manifold satisfying 
\begin{equation}
 \partial\overline{\hyp}\subset\mathcal E^+
    \,,
 \label{6XII26.HI.Iplus.boundary}
\end{equation}
and meeting every generator of $\mathcal E^+$ exactly once.
\end{Definition}

The resulting properties of $(\mcM,g)$ provide several ingredients of the proof of Theorem~\ref{6XII26.HI.theorem}, the reader is referred to \cite{ChruscielCosta2008} for details.

\section{No Diophantine condition}
\label{s6XII26.HI.elliptic}

In our setting we have:

\begin{Proposition}
\label{6XII26.HI.prop}
Equation~\eqref{6XII26.HI.h} has a smooth solution $h$.
If $g$, $\mathcal H$ and $\hsection$ are analytic, then $h$ can be chosen analytic.
\end{Proposition}

\begin{proof}
\emph{Step 1: an identity.}
Set 
\begin{equation}
 B_a:=\beta_a+2D_aF
    \,,
 \qquad
 \mathcal P:=D^aD_a+B^aD_a
    \,,
 \label{6XII26.HI.defs}
\end{equation}
and
\begin{equation}
 Q_{ab}
 :=\mathcal R_{ab}-D_{(a}B_{b)}-\frac12B_aB_b
 {{}-\frac{2\Lambda}{d-2}\gamma_{ab}}
    \,.
 \label{6XII26.HI.Q}
\end{equation}
Equations~\eqref{6XII26.HI.horizon} and~\eqref{6XII26.HI.F} give
\begin{equation}
 \Lie_sB_a=-2D_a\alpha+2D_a\alpha=0
    \,.
 \label{6XII26.HI.LsB}
\end{equation}
Since $s$ is a Killing vector field of $\gamma$, it holds that
\begin{equation}
 [\Lie_s,\mathcal P]=0
    \,.
 \label{6XII26.HI.commutator}
\end{equation}

Let
\begin{equation}
 C_{ab}:=\left.\Lie_\ell\gamma_{ab}\right|_{\mathcal H}
    \,,
 \qquad
 \Psi:=\frac12\rho \gamma^{ab}C_{ab}
 \,,
 \label{6XII26.HI.C}
\end{equation}
Consider the components of the vacuum Einstein equations tangent to the sections~\cite[equation~(96)]{HollandsIshibashiExtremal}.
At $r=0$, where $\Lie_n\gamma_{ab}=0$, they read
\begin{equation}
 \begin{aligned}
 0
 &=-\Lie_nC_{ab}-\alpha C_{ab}
  +\mathcal R_{ab}-D_{(a}\beta_{b)}-\frac12\beta_a\beta_b
  {{}-\frac{2\Lambda}{d-2}\gamma_{ab}}
\\
 &{{}=-\Lie_nC_{ab}-\alpha C_{ab}
  +Q_{ab}-\frac2\rho\left(D_aD_b\rho+B_{(a}D_{b)}\rho\right)}
    \,.
 \end{aligned}
 \label{6XII26.HI.HI96}
\end{equation}
The second equality follows from~\eqref{6XII26.HI.Q} and 
\begin{equation}
 \beta_a=B_a+2D_a\log\rho
    \,.
 \label{6XII26.HI.substitutions}
\end{equation}
The tensor $C_{ab}$ is invariant under the flow of $t$, because $\gamma_{ab}$ and $\ell$ are.
Hence, by~\eqref{6XII26.HI.t},
\begin{equation}
 \Lie_tC_{ab}=0
    \,,
 \qquad
 \Lie_nC_{ab}=-\Lie_sC_{ab}
    \,.
 \label{6XII26.HI.LnC}
\end{equation}
{Further, $\Lie_s\rho=-\alpha\rho$ by~\eqref{6XII26.HI.F}.}
Multiplying~\eqref{6XII26.HI.HI96} by $\rho$ we therefore obtain
\begin{equation}
 \Lie_s(\rho C_{ab})
 =2D_aD_b\rho+2B_{(a}D_{b)}\rho-\rho Q_{ab}
    \,.
 \label{6XII26.HI.tensor.identity}
\end{equation}
The tensors $\gamma$, $B$ and $Q$ are invariant under the flow of $s$, hence under $\mathbb T$. 

{We apply $\mathcal A$ to~\eqref{6XII26.HI.tensor.identity}.
The left-hand side averages to zero, since $\mathcal A(\Lie_sU)=0$.
On the right-hand side we use~\eqref{6XII26.HI.average.D}, the invariance of $B$ and $Q$ under $\mathbb T$, and~\eqref{6XII26.HI.normalisation}:}
\begin{equation}
 \begin{aligned}
 \mathcal A(D_aD_b\rho)&=D_aD_b(\mathcal A\rho)=0
    \,,
\\
 \mathcal A(B_{(a}D_{b)}\rho)&=B_{(a}D_{b)}(\mathcal A\rho)=0
    \,,
\\
 \mathcal A(\rho Q_{ab})&=(\mathcal A\rho)\,Q_{ab}=Q_{ab}
    \,.
 \end{aligned}
 \label{6XII26.HI.averages}
\end{equation}
Thus
\begin{equation}
 Q_{ab}=0
    \,.
 \label{6XII26.HI.Q.zero}
\end{equation}
This is the vacuum near-horizon equation
{with cosmological constant}%
; compare~\cite[equation~(4.4)]{MoncriefIsenberg1983}
{for $\Lambda=0$}
or~\cite[equation~(1)]{DunajskiLucietti2026}. Note, however, that this equation has been previously derived assuming a Killing horizon, while we have not assumed this, as our aim is to show that there is one.

The trace of~\eqref{6XII26.HI.tensor.identity} now gives
\begin{equation}
 \Lie_s\Psi=\mathcal P\rho
  \quad
  \Longleftrightarrow
 \quad
 \mathcal P(1-\rho)=-\Lie_s\Psi
    \,.
 \label{6XII26.HI.identity}
\end{equation}

\medskip

\noindent\emph{Step 2: an elliptic equation.}
The strong maximum principle gives $\ker\mathcal P=\mathbb R$~\cite[Theorem~3.5]{GilbargTrudinger2001}.
{
Fix $\lambda\in(0,1)$.
By Schauder theory~\cite[Chapter~6]{GilbargTrudinger2001}, the operator
\begin{equation}
 D^aD_a-1:C^{2,\lambda}(\hsection)\to C^{0,\lambda}(\hsection)
 \label{6XII26.HI.Schauder}
\end{equation}
is an isomorphism.
The difference
\begin{equation}
 \mathcal P-(D^aD_a-1)=B^aD_a+1
 \label{6XII26.HI.difference}
\end{equation}
maps $C^{2,\lambda}(\hsection)$ continuously into $C^{1,\lambda}(\hsection)$.
The embedding of $C^{1,\lambda}(\hsection)$ into $C^{0,\lambda}(\hsection)$ is compact.

{We write}
\begin{equation}
 \mathcal P
 =(D^aD_a-1)\Bigl(1+(D^aD_a-1)^{-1}(B^aD_a+1)\Bigr)
    \,.
 \label{6XII26.HI.factorisation}
\end{equation}
{The first factor is an isomorphism.
The second factor is the identity plus a compact operator on $C^{2,\lambda}(\hsection)$.
The Fredholm alternative applies to it: its range is closed, with codimension equal to the dimension of its kernel.}
Hence
\begin{equation}
 \mathcal P:C^{2,\lambda}(\hsection)\to C^{0,\lambda}(\hsection)
 \label{6XII26.HI.Fredholm}
\end{equation}
is Fredholm of index zero, by the Riesz--Schauder theory~\cite[Theorem~6.6]{Brezis2011}.
Since $\ker\mathcal P=\mathbb R$, its range is closed and has codimension one in $C^{0,\lambda}(\hsection)$.

No non-zero constant lies in the range of $\mathcal P$.
Indeed, let $\mathcal Pw=c_0$ with $w\in C^{2,\lambda}(\hsection)$ and $c_0\in\mathbb R$.
}%
At a maximum of $w$ we have $D_aw=0$ and $D^aD_aw\leq0$, hence $c_0\leq0$.
At a minimum we obtain $c_0\geq0$.
Thus $c_0=0$.

{Now,  the range of $\mathcal P$ is closed, has codimension one, and does not contain the constant $1$.
By the Hahn--Banach theorem~\cite[Corollary~1.8]{Brezis2011}, there is a continuous linear functional $\phi\neq0$ on $C^{0,\lambda}(\hsection)$ which vanishes on the range of $\mathcal P$.
Its kernel contains the range, and both have codimension one.
Hence they coincide.
In particular $\phi(1)\neq0$, and we normalise $\phi$ so that}
\begin{equation}
 \ker\phi=\mathcal P\bigl(C^{2,\lambda}(\hsection)\bigr)
    \,,
 \qquad
 \phi(1)=1
    \,.
 \label{6XII26.HI.phi}
\end{equation}
{For every $f\in C^{0,\lambda}(\hsection)$ the function $f-\phi(f)$ is annihilated by $\phi$.
So it lies in the range of $\mathcal P$.
This gives}
\begin{equation}
 C^{0,\lambda}(\hsection)
 =\mathcal P\bigl(C^{2,\lambda}(\hsection)\bigr)\oplus\mathbb R
    \,.
 \label{6XII26.HI.splitting}
\end{equation}
Consequently, there is exactly one constant $c$ such that some $h\in C^{2,\lambda}(\hsection)$ solves
\begin{equation}
 \mathcal Ph=-\Psi+c
    \,.
 \label{6XII26.HI.elliptic.equation}
\end{equation}
The function $h$ is unique modulo constants.
It is smooth by elliptic regularity~\cite[Theorem~6.17]{GilbargTrudinger2001}.

\medskip

\noindent\emph{Step 3: conclusion.}
We apply $\Lie_s$ to~\eqref{6XII26.HI.elliptic.equation}.
By~\eqref{6XII26.HI.commutator} and~\eqref{6XII26.HI.identity},
\begin{equation}
 \mathcal P\bigl(\Lie_sh-(1-\rho)\bigr)=0
    \,.
 \label{6XII26.HI.final}
\end{equation}
Hence $\Lie_sh-(1-\rho)$ is constant.
Its average vanishes, because $\mathcal A(\Lie_sh)=0$ and $\mathcal A\rho=1$.
Thus~\eqref{6XII26.HI.h} holds.

\medskip

\noindent\emph{Analyticity.}
Suppose that $g$, $\mathcal H$ and $\hsection$ are analytic.
Then $F$, normalised by~\eqref{6XII26.HI.normalisation}, is analytic~\cite[discussion following equations~(25) and~(26), and footnote~4]{HollandsIshibashiExtremal}.
So the coefficients of $\mathcal P$ and the function $\Psi$ are analytic.
Hence $h$ is analytic~\cite{MorreyNirenberg1957}.
\end{proof}

%
 
{
\begin{proof}[Proof of Theorem~\ref{6XII26.HI.smooth.theorem}]
If $t$ is tangent to the generators of $\mathcal H$, take $K=t$.
Otherwise let $h$ be as in Proposition~\ref{6XII26.HI.prop}.
By~\cite[equations~(16)--(22)]{HollandsIshibashiExtremal} there are Gaussian null coordinates $(\tilde u,\tilde r,\tilde x^a)$ near $\mathcal H$, with fields $\tilde\alpha$, $\tilde\beta_a$, $\tilde\gamma_{ab}$ as in~\eqref{6XII26.HI.gnc}, such that $\tilde\alpha=0$ on $\mathcal H$.
These fields are invariant under the flow of $t$.
Let $\mathcal U$ be the domain of these coordinates.
Shrinking it, we can assume that
\begin{equation}
 \mathcal U=\{|\tilde r|<\epsilon(\tilde u)\}
 \label{6XII26.HI.U}
\end{equation}
for a positive function $\epsilon$.
If $t$ is complete near $\mathcal H$, one can take $\epsilon$ constant.
Set
\begin{equation}
 K:=\partial_{\tilde u}
    \,,
 \qquad
 \tilde\ell:=\partial_{\tilde r}
    \,.
 \label{6XII26.HI.K}
\end{equation}
Then $K=e^Fn$ on $\mathcal H$, and $[t,K]=0$.

{
The remainder of the proof is contained in~\cite{HollandsIshibashiExtremal,HollandsIshibashiWald2007}, as follows.
For $\Lambda=0$, equation~\eqref{6XII26.HI.formal.Killing} with $\ell=\tilde\ell$ is proved in~\cite[Section~2, after the proof of Lemma~1]{HollandsIshibashiExtremal}.
A cosmological constant is included in the models of~\cite[Section~3]{HollandsIshibashiExtremal}.
A tensor field whose Lie derivatives of all orders along $\tilde\ell$ vanish on $\mathcal H$ vanishes to infinite order there.
Hence~\eqref{6XII26.HI.formal.Killing} holds for every transverse $\ell$.

If $t$ is not tangent to the generators, the fields $\psi_i$ are constructed in~\cite[Section~3]{HollandsIshibashiWald2007}; compare~\cite[before Theorem~2]{HollandsIshibashiExtremal}.
Their components in the coordinates $(\tilde u,\tilde r,\tilde x^a)$ do not depend on $\tilde u$ and $\tilde r$.
So the $\psi_i$ are defined on all of $\mathcal U$, and their flows are $2\pi$-periodic there.

In the analytic case, $h$ is analytic by Proposition~\ref{6XII26.HI.prop}.
Hence so are the new coordinates, $K$ and the $\psi_i$.
The tensor fields $\Lie_Kg$ and $\Lie_{\psi_i}g$ are then analytic and vanish to infinite order on $\mathcal H$.
So they vanish on the connected set $\mathcal U$.
}%
\end{proof}
}%

{\small
\bibliographystyle{plainnat}
\bibliography{HollandsIshibashiElliptic_6XII26}
}

\end{document}